\documentclass[%
reprint,
floatfix,
superscriptaddress,
nofootinbib,
 amsmath,amssymb,
aps,
prl,
]{revtex4-2}

\usepackage{graphicx}%
\usepackage{dcolumn}%
\usepackage{bm}%
\usepackage[normalem]{ulem}
\usepackage{comment}
\newcommand{\SMnote}[1]{Sec.~S#1 of the Supplemental Material~\cite{SM}}
\newcommand{\EM}[1]{End Matter (Appendix~#1)}
\newcommand{\EMb}[1]{End Matter, Appendix~#1}

\usepackage{xcolor}
\usepackage{braket}
\begin{document}

\preprint{APS/123-QED}

\title{
What's in a contact? Limited contact time reshapes epidemics on networks
}

\author{Akshara Aravinda}
\email{akshara.aravinda@nbi.ku.dk}
\affiliation{Niels Bohr Institute, University of Copenhagen, Copenhagen, Denmark}
\affiliation{PandemiX Center, Roskilde University, Roskilde, Denmark}
\author{Ari S. Freedman}%
\affiliation{Hopkins Marine Station, Stanford University, Pacific Grove, CA, USA}
\affiliation{Department of Plant Biology, University of Vermont, Burlington, VT, USA}
\affiliation{Vermont Complex Systems Institute, University of Vermont, Burlington, VT, USA}
\author{Ulrik Hvid}
\affiliation{Niels Bohr Institute, University of Copenhagen, Copenhagen, Denmark}
\affiliation{PandemiX Center, Roskilde University, Roskilde, Denmark}
\author{Kim Sneppen}
\affiliation{Niels Bohr Institute, University of Copenhagen, Copenhagen, Denmark}
\author{Bjarke Frost Nielsen}
\email{bjarkenielsen@nbi.ku.dk}
\affiliation{Niels Bohr Institute, University of Copenhagen, Copenhagen, Denmark}
\affiliation{High Meadows Environmental Institute, Princeton University, Princeton, NJ, USA}
\affiliation{PandemiX Center, Roskilde University, Roskilde, Denmark}
\date{\today}%

\begin{abstract}
Models of epidemics on networks generally assume total contact time scales with degree. Examining social and sexual contact data, we find this holds for sexual networks but is strongly violated for social contact. Using an edge-based framework, we show that (scale-free) social contact networks retain an epidemic threshold -- contradicting the classic result that thresholds vanish -- while sexual networks remain threshold-free. The degree-time relation $\tau_k$ emerges as the central object governing degree bias, transmission tree topology and epidemic curve shape.

\end{abstract}

\maketitle

Network models are powerful tools for understanding spreading processes such as infectious disease outbreaks, where contact between individuals facilitates the spread. In particular, models of disease spread in heterogeneous networks have led to some remarkable results.
Among these, the absence of an epidemic threshold in scale-free (SF) networks is striking \cite{pastor2001epidemic,boguna2013nature,lee2013epidemic}, since it implies that even the most feeble of infections can spread in a sufficiently heterogeneous contact network. Another central result is that of \textit{degree bias}, meaning that high-degree nodes (``hubs'') tend to become infected preferentially and early, leading to a highly skewed prevalence curve \cite{PhysRevLett.92.178701}. These results have helped shape thinking about interventions: that highly connected nodes form a ``core group'' that sustains outbreaks \cite{yorke1978dynamics}; that immunization targeting the core group is significantly more effective than random immunization \cite{pastor2002immunization,cohen2003efficient}; and that the resulting heavy-tailed transmission networks aid contact tracing \cite{nielsen2021differences,kojaku2021effectiveness}. These notions, while rooted in sexual transmitted infection epidemiology, have often been assumed to extend to respiratory infections spread during social contact \cite{hartnett2021modelling,10.1371/journal.pgph.0005584,wong2020evidence, szapudi2020heterogeneity, Christakis2010SocialNS}.

\begin{figure}
    \centering
    \includegraphics[width=1.0\linewidth]{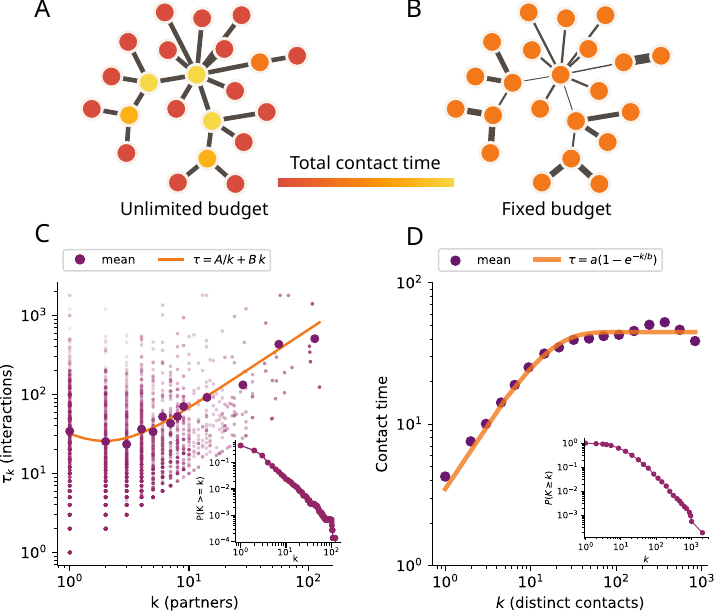}
    \caption{\textbf{Model approach and empirical contact data} \textbf{A)} In the unweighted case, total contact time for each node scales with its degree without bounds, i.e. $\tau_k \sim k$. \textbf{B)} In the opposite extreme, $\tau_k=\text{const}$ and each edge is weighted by  $1/(kj)$ with $k$ and $j$ the degrees of the nodes involved.  \textbf{C)} Contact data from the RADAR study \cite{mustanski2020very}. The total number of interactions (sexual acts) $\tau_k$ as a function of degree (distinct partners in 6mo period) $k$. Contact time first drops with $k$ and then grows linearly, approximated by $\tau_k = A/k + Bk$, $A\approx 25$ and $B \approx 6.5$. Inset: Complementary cumulative degree distribution. The degree distribution $P_k$ is approx. SF  with exponent $\lambda = 2.6$. \textbf{D)} Contact data from Danon et al. \cite{danon2013social}. Total contact time $\tau_k$ as a function of number of distinct contacts $k$. The contact time first increases approximately linearly with $k$, but later flattens out, approximated by $\tau_k = a(1-e^{-k/b})$, $a \approx 45$ and $b \approx 12$. Inset: Complementary cumulative degree distribution. The degree distribution is approx. SF with exponent $2.6$. See \SMnote{2} for details on data analysis and fits.
    }
    \label{fig:Fig1}
\end{figure}

However, these results rely on an implicit assumption: that an individual's total contact time scales proportionally with their number of unique contacts. Put differently, it is typically assumed that a highly connected individual allots the same amount of time to each connection as a low-degree node does. Empirical contact studies suggest that this holds for some interaction types and not for others. For social contact, total contact time saturates with increasing degree (Fig. \ref{fig:Fig1}D, \cite{danon2013social}). For sexual contact, the number of interactions continues to scale with the number of partners, even at high partner counts (Fig. \ref{fig:Fig1}C, \cite{mustanski2020very}). This raises a fundamental question: how robust are seminal results of epidemic network theory to realistic constraints on contact \textit{time}? Here, ``contact time'' is used in a general sense, covering face-to-face social contact in the first case and number of sexual interactions in the second.

In well-mixed models with heterogeneous contact rates $r$, the critical transmissibility $\beta_c \propto \Braket{r}/\Braket{r^2}$ can be pushed arbitrarily low by increasing heterogeneity \cite{May1989}. However, such models conflate the \textit{number} of distinct contacts with contact \textit{time}. Classical network theory implicitly assumes proportionality between contact time and degree, and the threshold for static networks under SIR-type dynamics $\beta_c \propto \braket{k}/\braket{k(k-1)}$ depends only on the moments of the degree distribution. Under these assumptions, the threshold thus vanishes for scale-free networks with exponent $\lambda < 3$ due to infinite degree variance \cite{boguna2013nature,pastor2001epidemic}.

In this Letter, we instead let the contact time between two connected nodes depend on the degrees of both (see Fig. \ref{fig:Fig1}A-B). We show that introducing empirically-motivated degree/time relations fundamentally alters outbreak dynamics in heterogeneous (SF) networks, including the existence of thresholds, degree bias, and the topologies of the resulting transmission networks. To capture these effects analytically, we make use of the edge-based compartmental modelling (EBCM) framework \cite{miller2011note, miller2012edge, rattana2014pairwise}, which gives high-precision ordinary differential description of outbreak dynamics on networks, as well as analytical expressions for central outbreak statistics. We validate our results throughout against agent-based simulations on networks with $N=10^6$ nodes.
 
We model degree/time relations via degree-dependent edge weights $w_{kj}$, such that the transmission rate across an edge is $\beta_{kj}=\beta_0 w_{kj}$, where $k$ and $j$ are the degrees of the nodes connected. We think of $w_{kj}$ as the contact time between nodes per unit of clock time. While the EBCM framework accommodates arbitrary $\beta_{kj}$, including asymmetric and non-separable forms, empirical data often constrain only the total contact time $\tau_k$ of a degree-$k$ node, i.e. the sum of its weights. As shown in \SMnote{1}, $w_{kj}=\frac{\braket{k}}{\braket{\tau}} \frac{\tau_k \cdot \tau_{j}}{k \cdot j}$ is the separable weighting function that respects the degree-time relation implied by $\tau_k$.

Contact time constraints on transmission rates were considered in \cite{PhysRevE.69.066105}, but only to motivate a phenomenological function that reduces transmission for high-degree nodes. Here, we consider empirically derived $\tau_k$ functions, as well as idealizations. We refer to the two theoretical extremes, $\tau_k \sim k$ and $\tau_k = \text{const.}$ as the \textit{unlimited} and \textit{fixed time budget} cases, and interpolate between them via $\tau_k \sim k^{1-\alpha}$ with $\alpha \in [0,1]$, corresponding to $w_{kj} \propto 1/(kj)^\alpha$. This class of weighting has appeared in various settings, including spin models \cite{PhysRevLett.95.098701}, models of mass transport \cite{PhysRevE.77.066105}, epidemic spreading (primarily mean field) \cite{PhysRevE.73.036116, Baxter_2021}, and opinion dynamics \cite{PhysRevE.83.066117}. Considering more general $\tau_k$ allows us to connect with empirical contact studies, and the degree-dependent EBCM framework then requires only the determination of $\tau_k$ and the degree distribution $P_k$ to determine the epidemic trajectory.

\begin{figure}
    \centering
    \includegraphics[width=0.75\linewidth]{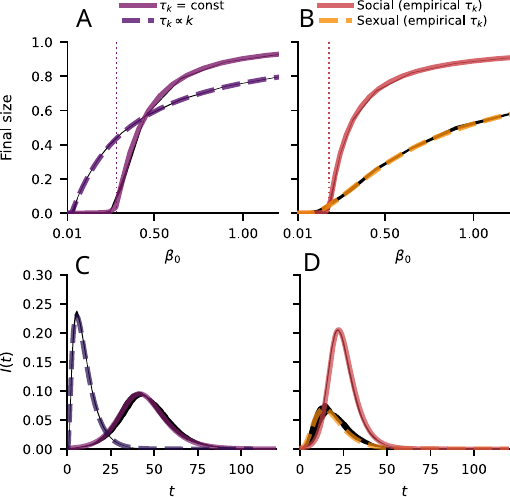}
    \caption{\textbf{Epidemic thresholds and time-evolution.} \textbf{A)} Idealized cases, $\tau_k \sim k$ and $\tau_k = \text{const}$, with asymptotically scale-free degree distribution with exponent $\lambda=2.6$. A clear epidemic threshold appears in the $\tau_k=\text{const}$, while none exists for $\tau_k \sim k$. \textbf{B)} Empirical cases, with $\tau_k$ and $P_k$ inferred from data in \cite{danon2013social,mustanski2020very}. The social contact case exhibits a clear epidemic threshold, while none is apparent in the sexual contact case. 
    \textbf{C)} For $\tau_k \sim k$, the prevalence curve is highly skewed (rapid rise, slow decline) while it is approximately symmetric for $\tau_k = \text{const}$. Here, $\beta_0=0.5$ (with $\braket{\tau}=1$). \textbf{D)} Prevalence curves in the empirical cases exhibit similar phenomenology (sexual case: skewed, social case: nearly symmetric). Overall attack rates differ due to not only $\tau_k$ but also $P_k$ differing between the two empirical cases. Here, $\beta_0=0.5$.
    In all cases, colored lines represent degree-dependent EBCM calculations while thin black bands represents the range of outcomes of agent-based simulations ($N=10^6$).
    In each case, $\braket{\tau}=1$ was enforced, to facilitate comparison. Recovery rate $\gamma=0.2$ everywhere.}
    \label{fig:Fig2}
\end{figure}

Moving to network dynamics, we consider configuration model contact networks generated on the basis of empirical degree distributions (Fig. \ref{fig:Fig1}). The social contact network is based on Danon et al. \cite{danon2013social} who collected survey responses from more than 5000 respondents in Great Britain to map the daily number of contacts as well as the contact \textit{time} of individuals. Their results thus yield an empirical $\tau_k$ function, as well as a degree distribution. The degree distribution is well-described by $P^\text{Danon}_k \sim k/(k_0 + k)^{\lambda+1}$, with exponent $\lambda \approx 2.6$ and $k_0=10$, while the degree-time relation has the approximate form $\tau^\text{Danon}_k = a(1-e^{-k/b})$ (Fig. \ref{fig:Fig1}). For sexual contact data, we rely on the RADAR study \cite{mustanski2020very}, detailing sexual contact data for a mainly YMSM (young men who have sex with men) cohort of 1161 individuals. Here, $P^\text{RADAR}_k \sim k^{-\lambda}(1-\exp(-k^2/k_0^2))$ with $\lambda \approx 2.6$ and $k_0=2$, where $k$ is the number of unique partners in a 6-month period, and $\tau^\text{RADAR}_k \sim A/k + Bk$ where $\tau_k$ denotes the total number of sexual \textit{interactions} in a 6-month period (Fig \ref{fig:Fig1}; see \SMnote{2} for details on data processing). For STIs, our $\tau_k$ may thus serve as a model of coital dilution \cite{sawers2011hiv}. 

Whereas some studies of sexual contact in primarily MSM networks have found exponents $\lambda \approx 1.8$ \cite{Hvid2025, Whittles2019}, the RADAR dataset implies a somewhat narrower degree distribution. This difference may partly reflect that RADAR asks specifically about anal sex partners, excluding most other types of sexual encounters.

Both degree distributions thus exhibit asymptotic power-law behavior ($P_k \sim k^{-\lambda}$) with exponents $\lambda \in (2,3)$. Standard network epidemic theory then predicts that neither network has an epidemic threshold. Whether this survives once contact time is accounted for depends on how $\tau_k$ scales with degree. %

To address the effects of different $\tau_k$ functions in static (``quenched'') as well as rapidly rewired (``annealed'') networks, we use the edge-based compartmental modeling (EBCM) framework \cite{miller2011note,miller2012edge} in the form generalized to degree-dependent transmission rates, $\beta_{kj}$, by Rattana et al. \cite{rattana2014pairwise} (re-derived in \SMnote{3}). The key idea is to follow a random edge from a \textit{base node} $v$ of degree $j$ to a \textit{test node} $u$ of degree $k$, where $u$ is not allowed to transmit. The central quantity of the theory is then $\theta_{kj}(t)$, the probability that the edge has not yet been traversed by an infectious dose. The central derived quantities are then $S(t)$, $I(t)$, $R(t)$, their degree-specific siblings $S_k(t)=P(S|k)$, $I_k(t)=P(I|k)$, and $R_k(t)=P(R|k)$ (the probability that a degree-$k$ node is resp. susceptible, infected or recovered).

The equation of motion for $\theta_{kj}(t)$ satisfies

\begin{align}
    \dot\theta_{kj} &= -\beta_{kj} \theta_{kj} + \beta_{kj}\, h_j + \gamma (1-\theta_{kj}),
\end{align} 
where $\gamma$ is the recovery rate, $\nu_k= k P_k/\langle k\rangle$ the degree distribution of a node reached by following a random edge, and $h_j:= S_j(0) \left(\sum_{l=1}^\infty \nu_l \theta_{jl} \right)^{j-1}$ represents the probability that the degree-$j$ base node has not received infection from its other $j-1$ edges. $S_k$ can be determined directly from $\theta_{kj}$ via $S_k = S_k(0) \left(\sum_{j=1}^\infty \nu_j \theta_{kj}\right)^k$
and $S(t) = \sum_k P_k S_k = \Braket{S_k}$. $I_k$ and $R_k$ are then evolved via $\dot{I}_k(t) = -\dot{S}_k - \gamma I_k(t)$ and $\dot R_k = \gamma I_k$. The remaining population fractions are then $I=\Braket{I_k}$ and $R=\Braket{R_k}$. Lastly, the degree distributions among infected nodes can be obtained using Bayes' theorem, $P(k|I) = \frac{I_k P_k}{I}$, and similarly for $P(k|S)$ and $P(k|R)$. We assume initial conditions such that $S_k(0)=1-\epsilon$ and $I_k(0)=\epsilon$, with $\epsilon \ll 1$ (independent of degree) and $\theta_{kj}(0)=1$.

In Fig. \ref{fig:Fig2}A-B, we consider the final outbreak size. This can be determined without solving differential equations, depending only on $\theta_{kj}(\infty)$. To determine it, we note that the probability that an infected degree-$j$ base node ever transmits to the degree-$k$ test node is $T_{kj}=\beta_{kj}/(\beta_{kj} + \gamma)$. The probability that a degree-$j$ node ever \textit{does} become infected is $1-h_j(\infty)$. Thus:
\begin{align}
    \theta_{kj}(\infty) &= 1-(1-h_j(\infty)) T_{kj},
\end{align}

an implicit function hat can be evaluated numerically given $w_{kj}$, $\beta_0$, $\gamma$ and $P_k$. In Fig. \ref{fig:Fig2}A, we consider the two theoretical extreme contact/time relations ($\tau_k \sim k$ and $\tau_k = \text{const}$). %
We find that, given the same asymptotically SF network topology, the $\tau_k = \text{const}$ assumption gives rise to an epidemic threshold, while the $\tau_k = k$ case exhibits no phase transition. Moving to the empirical $\tau_k$ and $P_k$ functions in Fig. \ref{fig:Fig2}B, the basic pattern repeats: 
the degree/time-relation $\tau^\text{Danon}_k$ for social contact leads to a clear epidemic threshold, while none appears for the sexual contact data. %

We find that the temporal evolution of an outbreak depends strongly on the degree/time relation (Fig. \ref{fig:Fig2}C-D)
Under the $\tau_k \sim k$ assumption (``unlimited contact time''), the prevalence initially rises sharply. In the $\tau_k=\text{const.}$ case, the prevalence curve is approximately symmetric but drawn-out. As shown in Fig. \ref{fig:Fig2}, direct numerical (agent-based) simulations agree well with the EBCM-based results. 

\begin{figure*}
    \centering  \includegraphics[width=0.8\linewidth]{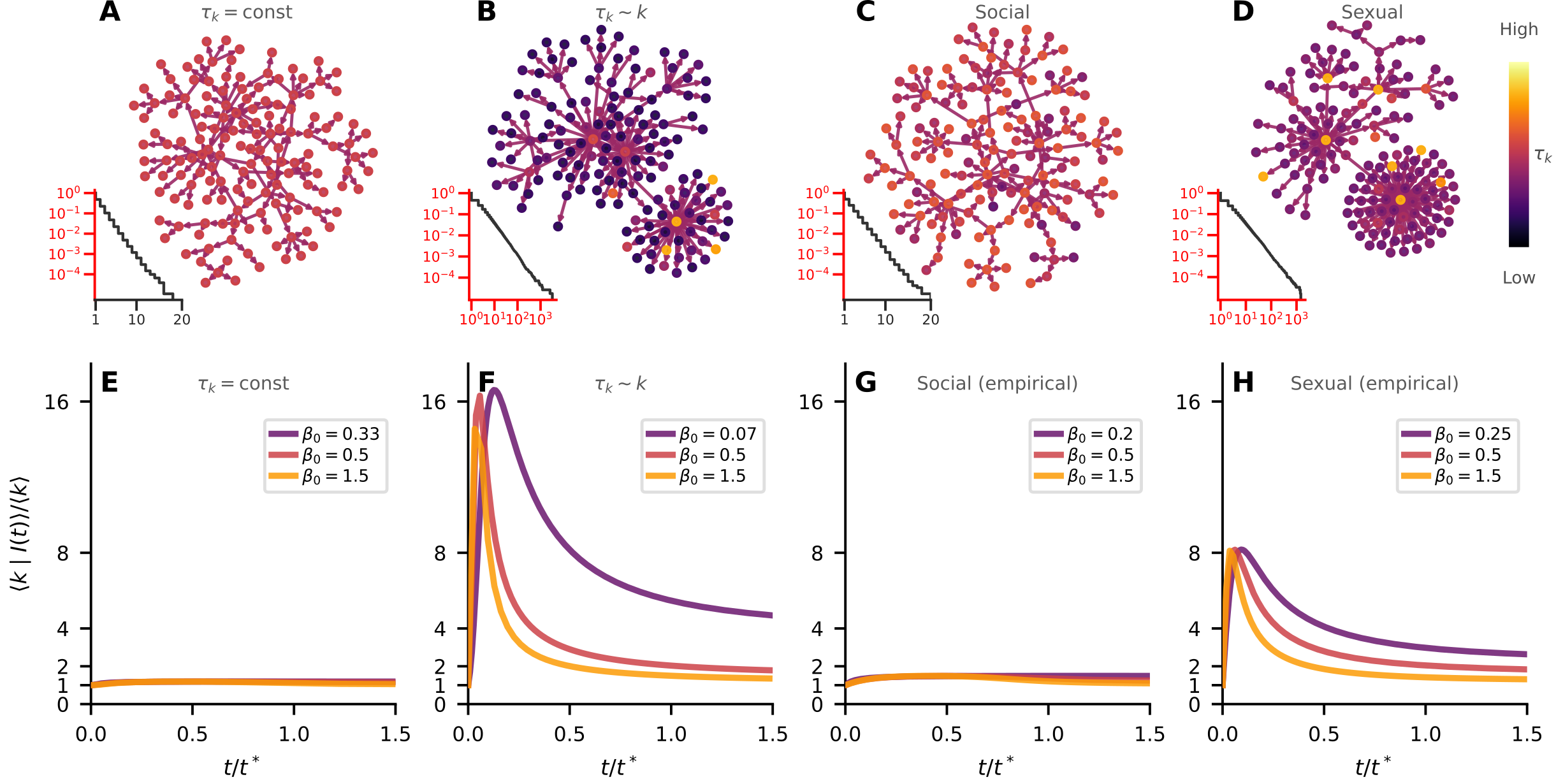}
    \caption{\textbf{A-D) Transmission networks} (not contact networks) arising from the theoretical and empirical contact assumptions. Insets show whole-epidemic out-degree distributions (offspring distributions). Agent-based network simulations with population size $N=10^6$. \textbf{A-B)} The two idealized time-degree relations, $\tau_k\sim \text{const}$ and $\tau_k \sim k$, with the same underlying contact network (asymptotically scale-free degree distribution with exponent $2.6$). For $\tau_k \sim k$, the resulting transmission network is approx.\@ power-law, while for $\tau_k \sim \text{const}$ it is approx.\@ geometric. \textbf{C-D)} Infection networks based on empirical $\tau_k$ functions and degree distributions. \textbf{E-H)} The average degree of infectious nodes relative to the network-wide mean ($\braket{k | I}/\braket{k}$) for the two idealized time-degree relations, $\tau_k \sim \text{const}$ and $\tau_k \sim k$, and the empirically determined $\tau_k$ and $P_k$ functions. The values of $\beta_0$ were chosen to show different phenomenology. The horizontal axis shows time $t$ scaled by the peak prevalence time, $t^*$. In panels E-G, the degree distribution is $P^\text{Danon}_k$, while in panel H it is $P^\text{RADAR}_k$.}
    \label{fig:Fig3}
\end{figure*}

Even in identical underlying contact networks, the different degree/time assumptions lead to markedly different transmission networks. 
A transmission network is a directed network in which two nodes are connected by an edge if one infected the other.
In Fig. \ref{fig:Fig3}A-B, we show typical fragments of transmission networks resulting from the idealized contact/time assumption, given statistically identical underlying contact networks (with $P_k=P^\text{Danon}_k$). The $\tau_k = \text{const.}$ case results in a geometric out-degree distribution -- the discrete analogue of the exponential distribution -- while the $\tau_k\sim k$ case produces an approximately power-law transmission network. More generally, the out-degree distribution approximates the neighbor distribution $\nu_k$ when $\tau_k \sim k$. In \SMnote{10}, we derive the offspring distributions for the early-phase epidemic in an annealed SF network. There, we find that $\tau_k \sim k$ results in a power law with exponent $\lambda-1$, indicating that probability of infection is proportional to degree, a manifestation of the friendship paradox \cite{feld1991your}. When instead $\tau_k =\text{const}$, the decay rate of the geometric distribution is $\ln\left(1+\tfrac{\gamma}{\braket{\tau} \beta_0}\right)$, independent of $\lambda$, mirroring classic SIR dynamics.
The quenched, whole-epidemic offspring distributions of Fig. \ref{fig:Fig3}A-B closely follow the shape of their annealed early-epidemic counterparts (SF for $\tau_k \sim k$, geometric for $\tau_k = \text{const}$) but with a somewhat steeper fall-off.  This is natural, since offspring numbers are limited by local saturation and population-wide decreasing susceptibility throughout.

For the social contact case (Fig. \ref{fig:Fig3}C), the transmission network most closely resembles the constant-$\tau$ case, while the sexual contact scenario (Fig. \ref{fig:Fig3}D) is well-represented by the $\tau_k \sim k$ assumption. The latter observation seems to suggest that the hypothesized effects of coital dilution \cite{sawers2011hiv} do not apply to the tail of the degree distribution among MSM.

In Fig. \ref{fig:Fig3}E-H, we explore \textit{degree bias}, meaning any degree-dependence in the risk of becoming infected. The $\alpha=1$ case exhibits low degree bias (the average degree among the infected population is close to the population-wide average at all times), while the $\alpha=0$ assumption results in strong degree bias.  However there is a slight residual degree bias even for $\alpha=1$. This, it turns out, has to do with the quenched nature of the network. In a heterogeneous mean-field (``annealed'') EBCM description (Fig. S1), we find that the degree bias disappears in the $\tau_k=\text{const}$ case, while it persists for $\tau_k\sim k$. This difference between mean-field and quenched dynamics may be understood via the next-generation matrix (NGM) as follows.

The (quenched) next-generation matrix $\mathcal{R}$ \cite{diekmann2010construction}, has elements ${\mathcal{R}_{kj}=(j-1) \nu_k  T_{kj}}$.
This is the expected number of secondary cases among degree-$k$ nodes that a newly infected degree-$j$ individual will give rise to in a susceptible population.
The residual degree preference noted in Fig. \ref{fig:Fig3}E for the uniform $\tau_k$ case can be understood via the NGM, by marginalizing over the infector degree $j$. The expected number of new infections among degree $k$ nodes in the early epidemic is thus
\begin{align}
    \mathcal{R}_{k} &= \frac{k}{\braket{k}} P_k \sum_j (j-1) \frac{\beta_{kj}}{\beta_{kj} + \gamma} I_j P_j,
    \label{eq:NGM_degree_dep}
\end{align}
where $I_j = P(I\vert j)$. This expression cannot be made simply $\propto$ $P_k$ (i.e. free of degree bias) by any choice of $\beta_{kj}$, independent of $\gamma$. However, in the annealed case (\SMnote{10}), choosing $\beta_{kj} \sim \frac{1}{kj}$ yields $\mathcal{R}^\text{ann}_k \sim P_k$, signifying degree neutrality.  A mechanistic explanation of this effect is provided in the \EM{A}.

The basic reproductive number is then $R_0 = \boldsymbol{\rho}(\mathcal{R})$, the spectral radius of $\mathcal{R}$ \cite{brouwer2022spectral}. As shown in \SMnote{6}, the $R_0$ in the annealed case is $R_0^\text{ann} = \tfrac{\beta_0}{\gamma} \tfrac{\braket{\tau^2}}{\braket{\tau}}$. While the magnitude of the annealed and quenched reproductive numbers differ, their convergence properties agree, meaning that $R_0$ diverges if $\braket{\tau^2}$ does. 
With $\tau_k \sim k^{1-\alpha}$ and $P_k \sim k^{-\lambda}$, the criterion for the existence of a threshold (a finite $R_0$) then becomes $\lambda > 3-2\alpha$. Revisiting Fig.~\ref{fig:Fig2}A-B, this relation explains why the saturating social $\tau_k$ function (which asymptotically behaves much like $\alpha=1$) results in a finite threshold, while the linearly growing sexual $\tau_k$ (mirroring the $\alpha\approx 0$ case) does not. The same critical condition governs phase transitions across other dynamical processes that share this weighting family \cite{PhysRevE.73.036116, Baxter_2021, PhysRevLett.95.098701, PhysRevE.77.066105, PhysRevE.83.066117}. 

Certain non-separable degree-dependent weightings are also quite natural. For example, $w_{kj}=1/\text{max}(k,j)$ corresponds to a situation where the highest-degree (``busiest'') node in any given contact unilaterally determines the contact time. Interestingly, the $\tau_k$ function corresponding to this rule (or its generalization $w_{kj}=1/\text{max}(k,j)^\alpha$) qualitatively resembles the social $\tau_k$ of Fig. \ref{fig:Fig1}D, as shown in \SMnote{5}.
Furthermore, the formalism can be extended to the case where the transmission rate is a stochastic (not just degree-dependent) variable, as done in \SMnote{4}. This allows for modeling overdispersion due to variable infectiousness (of e.g. biological origin) as observed in pathogens such as SARS-CoV-2 \cite{nielsen2021covid,sneppen2021overdispersion,nielsen2023counterintuitive}.

The effectiveness of interventions targeting hubs are likewise determined by the interplay of $\tau_k$ and $P_k$. The classical advantage of targeting highly connected individuals \cite{pastor2002immunization,cohen2003efficient} persists for sexual contact, consistent with the central role of heavy-tailed partner distributions in the 2022 mpox outbreak \cite{Hvid2025}, but is strongly diminished for social contact, as shown in the \EM{B}.  

Our approach complements earlier work relaxing the proportionality between contact time and degree. Numerical studies have drawn the number of contacts and total activity from separate distributions \cite{Britton2011,MoslonkaLefebvre2012,Hvid2025}, at the cost of analytical transparency. Kamp et al. \cite{kamp2013epidemic} treated the more general case of joint degree-weight distributions, using approximations whose validity depends on the specifics of the distributions involved. Our approach makes the incorporation of empirical data straightforward, requiring only a parametrization of $P_k$ and $\tau_k$.

While we assumed configuration model networks, realistic networks tend to be cliquish, and thresholds are known to vanish in clustered networks as well, under the $\tau_k \sim k$ assumption \cite{serrano2006percolation}.
In general, an extension of the current framework to include clustering and assortativity would thus be of priority.

Much of the power of network models owes to their generality. Apart from clustering, they allow for fixed or fluctuating contact structures \cite{gross2006epidemic}, and quenched host heterogeneity \cite{nielsen2021covid}, and nodes may represent individual hosts, farms  \cite{shirley2005diseases,robinson2007recent,leung2023simulating,craft2015infectious}, regions at any desired granularity \cite{brockmann2013hidden,balcan2009multiscale}. However, as we have shown here, the particularities of \textit{contact} matter. Assuming unbounded contact time -- or bandwidth -- may be appropriate for public internet servers (considering the spread of computer viruses \cite{pastor2001epidemic,pastor2001dynamics,pastor2002immunization}) and defensible for sexual contact. $\tau_k$ may even grow superlinearly with degree (as for passenger flow in airline networks \cite{barrat2004architecture}). But for social contact -- often a determinant of the spread of respiratory infections -- contact time saturation must be considered.

Our results thus refine the classical picture of epidemic spread in heterogeneous networks. When total contact time increases proportional to degree the infection spreads hierarchically from hubs towards progressively less connected individuals. When contact time saturates, as for social contact, the infection reaches individuals almost independent of their degrees and produces an exponential transmission network, resembling that of a homogeneous population. These results have practical consequences for control strategies. The importance of targeting highly connected individuals for screening, surveillance, and vaccination remains relevant for STIs, whereas such strategies may perform worse than expected for respiratory pathogens (\EMb{B}). Whereas thinking purely in terms of heterogeneous contact rates $r$ leads to the mean-field result $R_0 \sim \braket{r^2}$, and considering only degree yields $R_0 \sim \braket{k^2}$, we have shown that accounting for the relation between degree and contact time leads to $R_0 \sim \braket{\tau^2}$. This measure depends on the degree-time relation $\tau_k$ as well as network topology via $P_k$.

With the framework presented here, empirical topological and contact time data can be straightforwardly included in network simulations, reflecting the viewpoint that intervention strategies informed by contact time alongside contact counts are best positioned to control epidemics.

\section*{Funding \& Acknowledgements}
The authors would like to thank Chadi M. Saad-Roy, Bryan T. Grenfell and Christian Berrig for insightful discussions. BFN acknowledges funding from the Carlsberg Foundation (CF24-1337). The PandemiX Center is funded by the Danish National Research Foundation (grant DNRF170). ASF acknowledges funding support from the National Science Foundation (DMS-2436120) to the University of Vermont.

\bibliography{biblio}

\onecolumngrid
\vspace{1.5em}
\begin{center}
\section*{End Matter}
\end{center}
\vspace{0.5em}
\twocolumngrid

\textit{Appendix A:  Residual degree bias arises from local saturation and infectious period variability}---The quenched NGM (Eq.~\eqref{eq:NGM_degree_dep})  predicts a residual degree bias even when $\tau_k \sim \text{const.}$, while none appears in the annealed case. Here, we provide a mechanistic explanation as to why high-degree nodes are at somewhat greater risk of infection.

Consider a susceptible degree-$k$ node. As a thought experiment, assume (for simplicity) that all partners are infected and of equal degree $j_0$. In the $\tau_k \sim \text{const.} =:\tau_0$ case, each partner transmits with rate $\Lambda/k$ (where $\Lambda \equiv  \beta_0\braket{k}\tau_0/j_0$) for a period $T$ drawn from an exponential distribution with mean $\braket{T} = 1/\gamma$. The probability of avoiding infection from all $k$ partners is then
\begin{equation}
    P_k^{\text{uninf}}=\left(\frac{\gamma}{\Lambda/k+\gamma}\right)^{k}
    =\left(1+\frac{b}{k}\right)^{-k},
    \label{eq:Puninf}
\end{equation}

with $b \equiv \Lambda/\gamma = \Lambda \braket{T}$. This decreases monotonically with $k$ from $P_{k=1}^{\text{uninf}} = 1/(1+b)$ to 

\begin{equation}
    P_{k\rightarrow \infty}^\text{uninf} = \lim_{k\rightarrow \infty} \left(1 + \frac{b}{k}\right)^{-k} = e^{-b} = e^{-\Lambda \braket{T}}.
    \label{eq:P_uninf_infin}
\end{equation}
This limit coincides with exposure to a single partner with a deterministic infectious period fixed at $\braket{T}$. Hence, a high-degree node is exposed to the average of $k$ infectious periods, which, by the law of large numbers, fluctuates very little about $\braket{T}$. 

By contrast, a degree-$1$ node is exposed to a single random period. Given $T$, it avoids infection with probability $\phi(T) = e^{-\Lambda T}$ so that $ P_{k=1}^{\text{uninf}}(T) = \phi(T)$, while $P_{k\rightarrow\infty}^{\text{uninf}} = \phi(\braket{T})$. To determine which of the two is more likely to avoid infection, we use Jensen's inequality. Since $\phi(T)$ is a convex function,
\begin{equation}
    P_{k=1}^{\text{uninf}} = \braket{\phi(T)} \geq \phi(\braket{T}) = P_{k\rightarrow \infty}^\text{uninf},
    \label{eq:Jensen}
\end{equation}

with equality only if $T$ is deterministic. The convexity of $\phi(T)$ implies that the infection probability $1-\phi(T)$ is a saturating function, i.e., each additional unit to the infectious period adds less risk than the previous one. Fluctuations resulting in a shorter-than-average infectious period reduce the risk by more than an equally longer period increases it. A low-degree node thus benefits from stochasticity in the infectious period. 

Equivalently, we can define $T_\text{eff}$ to be the effective infectious period that would yield the same infection probability, i.e., $\phi(T_\text{eff})=P_1^{\text{uninf}}$. Setting $\phi(T_\text{eff}) = \gamma/(\gamma+\Lambda)$ we get
\begin{equation}
    \frac{T_\text{eff}}{\braket{T}} = \frac{\text{log}(1+b)}{b}
\end{equation}
which, as expected, is strictly less than 1.

In an annealed network, partners are drawn continuously at every time step, and no node is exposed to a single partner's infectious period throughout. The central quantity is now the rate of acquiring infection, $r_{\text{inf}} = k\cdot \beta_{kj_0}$. This rate is independent of $k$ for $\tau_k \sim \text{const.}$ and the degree bias therefore vanishes.  

\vspace{0.4cm}
\textit{Appendix B: Contact-time saturation weakens hub-targeted immunization}---Classical theory predicts that immunizing the most connected individuals is more effective than immunizing at random \cite{cohen2003efficient, pastor2002immunization, hartnett2021modelling, wong2020evidence, 10.1371/journal.pgph.0005584, szapudi2020heterogeneity, Christakis2010SocialNS}. We ask whether this advantage survives for the empirical social and sexual contact networks of Fig.~\ref{fig:Fig1}.

We model ``pre-emptive'' immunization by preventing a fraction $r_k$ of degree-$k$ nodes from acquiring and transmitting the infection. This is equivalent to setting $R_k(0) = r_k$, where random immunization corresponds to $r_k = r$ for all $k$, and targeted immunization progressively removes nodes in decreasing order of degree, until the total fraction of immunized nodes equals $r$. The equation of motion for $\theta_{kj}$ now becomes

\begin{equation}
 \dot\theta_{kj} = -\beta_{kj} \theta_{kj} + \beta_{kj}\,\left[ h_j + R_j(0)\right] + \gamma (1-\theta_{kj}).
\end{equation}

The effects of random versus targeted immunization on a static network can be intuited by looking at the annealed reproduction number for the resulting epidemic:
\begin{equation}
    R_0^{\text{ann}}(r) = \frac{\beta_0}{\gamma}\,\frac{\sum_k P_k(1-r_k)\,\tau_k^2}{\braket{\tau}}, 
\end{equation}
Random immunization reduces $R_0$ by a factor $1-r$ independently of $\tau_k$. Targeted immunization only removes the high-degree tail of $\braket{\tau^2}$, which is significantly more effective when hubs carry a large share of $\braket{\tau^2}$, than when $\tau_k$ saturates with degree.

\begin{figure}[h]
\centering
\includegraphics[width=\linewidth]{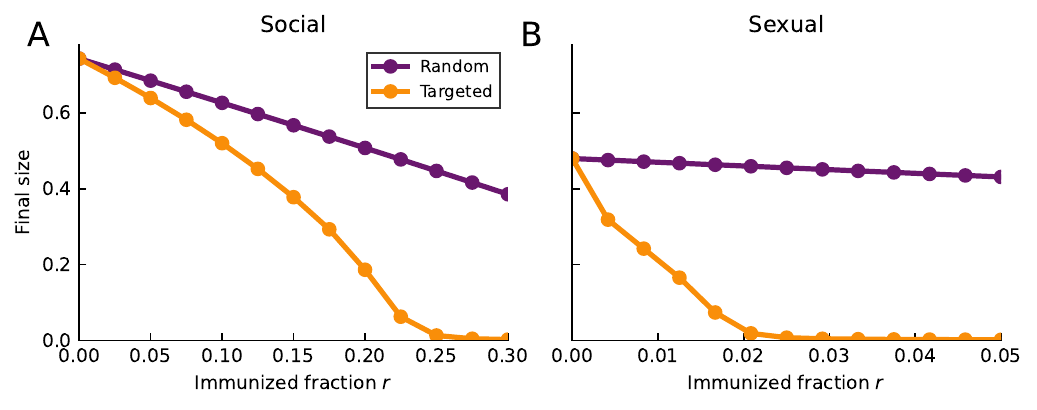}
\caption{\textbf{Random vs.\ targeted immunization.} Final size (excluding
immunized nodes) as a function of immunized fraction $r$, for the empirical
\textbf{A)} social and \textbf{B)} sexual contact networks. $\beta_0=0.5$, $\gamma=0.2$,
$\braket{\tau}=1$.}
\label{fig:EM}
\end{figure}

Fig.~\ref{fig:EM} shows the final size as a function of the total immunized fraction $r$, computed using the quenched degree-dependent EBCM. For social contact, the final size reduces gradually under both strategies, and targeting offers only a modest advantage over random immunization (Fig.~\ref{fig:EM}(a)). For sexual contact, however, immunizing even a tiny fraction of the most connected individuals, the core group, is enough to prevent a large outbreak (Fig.~\ref{fig:EM}(b); note the vastly different horizontal scales).

\end{document}